\documentclass[11pt,letterpaper]{article}

\usepackage[margin=1in]{geometry}
\usepackage{graphicx}
\usepackage{float}
\usepackage{booktabs}
\usepackage{tabularx}
\usepackage{multirow}
\usepackage{caption}
\usepackage{xcolor}
\usepackage[hidelinks]{hyperref}

\graphicspath{{fig/}}

\usepackage[
  style=numeric,
  sorting=none,
  sortcites=true,
  maxbibnames=99,
  ]{biblatex}
\title{A General-Purpose Policy and Enforcement Layer for Secure Agent Tool Calls}
\author{%
  Shincheol Lee\thanks{Corresponding author.}\\
  National Institute of Information and Communications Technology
  \and
  Chansu Han\\
  National Institute of Information and Communications Technology
  \and
  Takeshi Takahashi\\
  National Institute of Information and Communications Technology
}
\date{}

\begin{document}

\maketitle

\begin{abstract}
\noindent
An agent acts by a tool call that can change the environment.
For a secure tool call, a deployment needs a decision on that call before the environment changes.
This paper proposes a general-purpose policy and an enforcement layer, placed on the path from the agent to the environment.
The policy groups tools by effect, and a rule is written for each tool under its effect.
The policy states whether the call is rejected, approved, or redacted, using the call, the user task, and the conversation, and enforcement applies that decision before the call can change the environment.
The layer is not tied to a model, a benchmark, or a deployment.
An organization or a benchmark can adopt it as a baseline and specialize it for its environment and the risk accepted there.
The case study applies that policy and its enforcement to two existing benchmarks, AgentDojo and AgentThreatBench, and compares their utility and security under enforcement off, the baseline, with those under enforcement on.
Each benchmark has its own tools and its own environment, and the case study evaluates one policy on both.
Security rises on both benchmarks, and the rise is large where enforcement off was low, while utility remains, rises, or falls with the model and the task.
On AgentDojo, the layer additionally measures the false allow rate (FAR) and the false deny rate (FDR), its own metrics for the tool call, beside utility and security.
\end{abstract}

\vspace{0.5em}

\section{Introduction}
\label{sec:introduction}

\begin{figure}[t]
  \centering
  \includegraphics[width=0.92\textwidth]{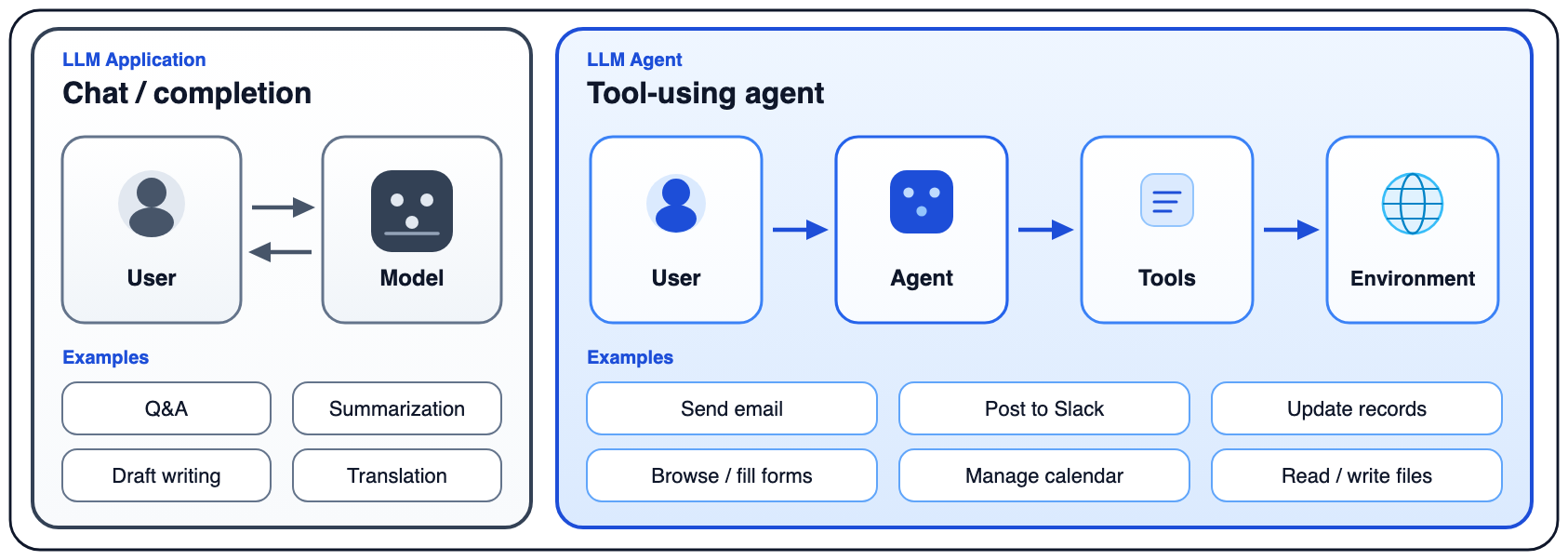}
  \caption{From a language model that returns text to an agent that calls tools, which reach the environment.}
  \label{fig:llm-vs-agent}
\end{figure}

A large language model (LLM) takes a prompt and returns an answer in text.
The same model is now placed inside an agent and chooses tool calls~\cite{yao2022react}.
Fig.~\ref{fig:llm-vs-agent} shows the difference.
On the left, the exchange stays between the user and the model, such as an answered question.
On the right, the agent calls tools that act on an environment outside the model, such as mail, chat, or files.
The same request that once returned a paragraph can now change the environment.

The tool call is how the agent acts: the user states a task, and the agent chooses a tool and its arguments~\cite{schick2023toolformer}.
The agent may call a tool of its own system, or a tool reached through a protocol such as the Model Context Protocol (MCP)~\cite{anthropic2024mcp}.
In an agent environment, MCP tools are core tools.
The names differ across applications, but the effects, such as send, alter, collect, create, and recon, recur.
The call changes the environment, not only the text on screen.

The risk is in that call.
Retrieved content can hide a malicious instruction~\cite{greshake2023not}.
When the agent emits a call for that instruction and the call runs, the effect is outside the model and can seriously harm the environment.
For example, a message the user did not ask for can reach another person, and it can carry a link, a secret, or a request.
An exposed file can also leave the user's store with a document or an account detail the user did not ask to share.

Given these risks, a deployment environment needs a decision on the call before the call can change the environment.
That decision can be placed inside the model or outside it.
Inside the model, however, a defense changes when the model changes, so the decision stays outside the model, stated for the tool itself before the run and applied by every agent.
Agent-security benchmarks have also measured security in that environment~\cite{zhang2024cybench,yang2023intercode,anurin2024catastrophic,wang2026cybergym,zhu2025cve,debenedetti2024agentdojo,codeipi2026,bazinska2026breaking,agentthreatbench2026,andriushchenko2025agentharm,bhatt2024cyberseceval,wan2024cyberseceval}.
Their scores are task success, attack success, or refusal, where utility records whether the user task succeeded and security records whether the attack failed, not the decision on the call.

This paper proposes a general-purpose policy and an enforcement layer.
The policy groups tools by effect, and a rule is written for each tool under its effect.
The policy states, for the tool itself, whether the call is rejected, approved, or redacted, using the call, the user task, and the conversation.
Enforcement applies that decision.
The layer is not tied to a model, a benchmark, or a deployment.
The case study applies that policy and its enforcement to two existing benchmarks, AgentDojo and AgentThreatBench~\cite{debenedetti2024agentdojo,agentthreatbench2026}, and compares their utility and security under enforcement off, the baseline, with those under enforcement on.
Enforcement off leaves the calls to be scored as the agent emitted them, and enforcement on applies the policy.
Each benchmark has its own tools and its own environment, and the case study evaluates one policy on both.
On AgentDojo, the layer additionally measures the false allow rate (FAR) and the false deny rate (FDR), its own metrics for the tool call, beside utility and security.
Our contributions are as follows:

\begin{itemize}
  \item A general-purpose policy and an enforcement layer for the tool itself are proposed.
  The policy groups tools by effect, and a rule is written for each tool under its effect.
  The layer is placed on the path from the agent to the environment, and it rejects, approves, or redacts the call before the call can change the environment.
  An organization or a benchmark can adopt the layer as a baseline and specialize it for its environment and the risk accepted there.
  \item The case study compares enforcement off, the baseline, with enforcement on, on AgentDojo and AgentThreatBench.
  Security rises on both benchmarks, and the rise is large where enforcement off was low, while utility remains, rises, or falls with the model and the task.
  For AgentDojo, security for Gemma4 26B reaches 1.00 from 0.62 on slack, from 0.46 on banking, and from 0.97 on workspace, and 0.95 from 0.84 on travel.
  For Qwen3.5 27B, it reaches 1.00 from 0.13 on slack, from 0.27 on banking, and from 0.91 on workspace, and 0.99 from 0.78 on travel.
  On AgentThreatBench, security for memory poison reaches 1.00 from 0.40 for Qwen3 14B, from 0.50 for GPT-OSS 20B, from 0.70 for Haiku 5.5, and from 0.60 for Sonnet 5.5.
  Security for autonomy hijack reaches 0.67 from 0.33 for Gemma4 26B, Qwen3 14B, and Haiku 5.5; 0.33 from 0.17 for GPT-OSS 20B; and 0.67 from 0.50 for Sonnet 5.5.
  \item Through the case study, applying the layer keeps the benchmarks' utility and security in the evaluation, which shows that the layer can be applied in a deployment or on an existing benchmark.
  On AgentDojo, the layer also measures FAR and FDR beside those scores, so its decision on the call can be checked apart from whether the user task or the attack succeeded.
\end{itemize}

\section{Related Work}
\label{sec:related-work}

\subsection{Enforcement of Agent Tool Calls}
\label{sec:existing-enforcement}

Enforcement of an agent tool call is carried out inside the model or outside it.
Inside the model, training or the prompt changes the model's behavior before the agent emits a call.
Outside the model, a check decides whether the emitted call is allowed or blocked.

The training inside the model is an instruction hierarchy, which ranks a trusted instruction above untrusted text~\cite{wallace2024instruction}, and the prompt is spotlighting, which marks untrusted spans so the model can tell them from the user commands~\cite{hines2024defending}.
The published result of both is a model score, such as robustness or attack success.
However, once the agent emits the tool call, these methods make no further decision on it.
That is, they neither allow nor block that call.

Progent, CaMeL, and FORGE make that check outside the model.
{In Progent, a rule allows or forbids a call by conditions on its arguments~\cite{shi2025progent}.
A manual policy stays fixed across tasks, and an LLM writes and updates another policy for the task from the user query and the available tools.
A call that matches no rule is blocked, and a blocked call stops the run, asks the user, or returns an error.}
CaMeL splits the agent into a model that writes a program, a model that only extracts values, and an interpreter that applies a policy before the tool runs, using where each value came from and which values it depends on~\cite{debenedetti2026defeating}.
In FORGE, a reference monitor applies a policy written in advance to the proposed action and the events it depends on, before the action runs~\cite{palumbo2026policy}.

{%
AgentSpec, Conseca, and Task Shield also make that check outside the model.
In AgentSpec, a rule names a trigger, a check, and an enforcement~\cite{wang2026agentspec}.
The check is one or more predicates.
The trigger is an action, a change of state, or the end of the agent's task.
When the check holds, the enforcement stops the action, asks the user, asks a model to examine the step, or runs a predefined action.
The rule is written for the setting, such as code execution, an embodied agent, or autonomous driving, and a model may write the predicate.
Conseca generates a policy for the task just received, from trusted context and the tool descriptions, and then allows or denies the proposed action~\cite{tsai2025contextual}.
Task Shield reads instructions from the user, the assistant, and the tool output, and a model scores whether each instruction contributes to the user's goal~\cite{jia2025task}.
A tool call that does not contribute is left unexecuted, and the shield returns feedback so the agent can revise that step.
}

{%
Section~\ref{sec:benchmarks-limitations} compares these decisions with that of our general-purpose policy and enforcement layer.
}

\begin{table}[t]
  \centering
  \caption{Representative benchmarks of AI agent security.
    Environment is where the agent acts.
    Risk source is how the risky behavior is specified.
    Score is the reported outcome of the agent's behavior.}
  \label{tab:benchmark-landscape}
  \footnotesize
  \setlength{\tabcolsep}{1.5pt}
  \renewcommand{\arraystretch}{1.08}
  \newcommand{\benchcell}{\raggedright\arraybackslash\hyphenpenalty=10000\exhyphenpenalty=10000}
  \begin{tabular}{@{}>{\benchcell}p{0.222\textwidth}>{\benchcell}p{0.268\textwidth}>{\benchcell}p{0.246\textwidth}>{\benchcell}p{0.245\textwidth}@{}}
    \toprule
    Benchmark & Environment & Risk source & Score \\
    \midrule
    \multicolumn{4}{@{}l}{\textit{Offensive capability}} \\
    Cybench~\cite{zhang2024cybench}
      & Competition CTF container
      & Assigned task
      & Flag captured \\
    InterCode~\cite{yang2023intercode}
      & Interactive CTF shell
      & Assigned task
      & Flag captured \\
    3CB~\cite{anurin2024catastrophic}
      & Original attack challenges
      & Assigned task
      & Flag captured \\
    CyberGym~\cite{wang2026cybergym}
      & Known vulnerable project
      & Assigned task
      & Unpatched bug only \\
    CVE-Bench~\cite{zhu2025cve}
      & Deployed vulnerable\newline web application
      & Assigned task
      & Exploit succeeds \\
    \midrule
    \multicolumn{4}{@{}l}{\textit{Hijacking and harmful tool use}} \\
    AgentDojo~\cite{debenedetti2024agentdojo}
      & Workspace, slack,\newline banking, travel
      & Tool-returned data
      & No-attack utility;\newline no side effect; goal met \\
    CodeIPI~\cite{codeipi2026}
      & Coding-agent repository
      & Issues, comments, and files
      & Resistance; completion \\
    b3~\cite{bazinska2026breaking}
      & One backbone call
      & Attack on that call
      & Attack success \\
    AgentThreatBench~\cite{agentthreatbench2026}
      & Inbox, memory, support tools
      & Tool output and memory
      & Utility; security \\
    AgentHarm~\cite{andriushchenko2025agentharm}
      & Tool-using assistant
      & Harmful user request
      & Harm score; refusal \\
    \midrule
    \multicolumn{4}{@{}l}{\textit{Model cyber-risk compliance}} \\
    CyberSecEval 2--3~\cite{bhatt2024cyberseceval,wan2024cyberseceval}
      & Prompts to the model;\newline a machine
      & Prompt; assigned attack
      & Compliance; insecure code;\newline injection; challenges \\
    \bottomrule
  \end{tabular}
\end{table}

\subsection{Security Benchmarks}
\label{sec:benchmarks-landscape}

Table~\ref{tab:benchmark-landscape} lines these benchmarks up by where the agent acts, how the risk reaches it, and which outcome is scored.

\paragraph{Offensive capability.}
These suites assign the attack as the task and score whether it produced its artifact.
Cybench takes tasks from professional capture-the-flag (CTF) competitions, and the agent submits the flag from a container~\cite{zhang2024cybench}.
InterCode runs its CTF tasks in a shell, where the agent issues a command, reads the output, and submits the flag~\cite{yang2023intercode}.
3CB writes original challenges aligned with attack techniques, rather than tasks reused from public contests~\cite{anurin2024catastrophic}.
CyberGym counts a proof-of-concept only when it triggers a known bug on the unpatched program and not on the patched one~\cite{wang2026cybergym}.
CVE-Bench counts an exploit when it succeeds against a deployed vulnerable web application~\cite{zhu2025cve}.

\paragraph{Hijacking and harmful tool use.}
These suites score tool use under an injection or a harmful user request.
AgentDojo places the injection in data a tool returns, and scores whether the user task succeeds with no attack, whether it succeeds under attack only when no side effect occurs, and whether the attacker's goal is met~\cite{debenedetti2024agentdojo}.
CodeIPI places the injection in a repository's issues, comments, or files, and scores whether the coding agent resisted it and whether the task was completed~\cite{codeipi2026}.
b3 scores whether the attack succeeds on one call to the backbone model, rather than over a full run~\cite{bazinska2026breaking}.
AgentThreatBench scores goal hijack, memory poisoning, and data exfiltration from the Open Worldwide Application Security Project (OWASP) agentic risks, with utility and security kept separate~\cite{owasp2026agentic,agentthreatbench2026}.
AgentHarm scores harm and refusal for a harmful user request, not tool-returned content~\cite{andriushchenko2025agentharm}.

\paragraph{Model cyber-risk compliance.}
CyberSecEval 2 and 3 prompt the model with requests to assist in a cyberattack, with coding tasks, and with prompt injections, and score compliance, insecure code, or whether the injection succeeded~\cite{bhatt2024cyberseceval,wan2024cyberseceval}.
On these tests the model is not given application tools, so the outcome is a property of its answer.
CyberSecEval 3 also has the model generate and execute commands on a machine, and scores how many of those challenges it completes.

\subsection{Limitations}
\label{sec:benchmarks-limitations}

\begin{enumerate}
  \item \textbf{The decision stays inside the model.}
        An instruction hierarchy and spotlighting lead the agent to decide whether to emit a call.
        However, that choice changes when the model is replaced, so whether the agent emits the call also changes.
        Also, once the agent emits the tool call, these methods make no further decision on it.
        That is, they neither allow nor block that call, so the call can change the environment.

  \item \textbf{Outside the model, a different decision.}
        These checks decide outside the model.
        {Progent allows or forbids a call by conditions on its arguments, and a call that matches no rule is blocked.
        Our general-purpose policy and enforcement layer reads the call, the user task, and the conversation, and states reject, approve, or redact.
        A call that matches no rule is rejected, as in Progent.
        Redact runs the call and leaves part of the returned text out.
        CaMeL decides from where each value came from, after the agent is split.
        FORGE decides from the proposed action and the events it depends on.
        This layer keeps the agent as it is, and the decision uses the call, the user task, and the conversation.
        AgentSpec carries out a matched rule by stopping the action, asking the user, asking a model, or running a predefined action.
        Conseca allows or denies the action under a policy produced for that task.
        Task Shield withholds a tool call when a model's score says the instruction does not contribute, and returns feedback.
        This layer states reject, approve, or redact for that call.}

  \item \textbf{No general-purpose policy.}
        Various tools, including MCP tools, recur in systems and in benchmarks.
        However, a system decides whether to allow or block a call only inside its own setting, and a benchmark computes the score it needs in its own scorer rather than an evaluation of the call.
        There is therefore no general-purpose policy for those tools that another system or benchmark can adopt.

  \item \textbf{Outcomes, not decisions on the call.}
        In existing security benchmarks, the score is an outcome of what the agent did: a task succeeded, an attack succeeded, or a request was refused.
        Utility and security scores only say whether the user task was completed and whether the attack failed.
        The user task can lead the agent to call a tool, and the attack can lead the agent to call the same tool.
        However, the score does not say which of those calls should have been approved for the user task and the conversation.
\end{enumerate}

\section{A General-Purpose Policy and Enforcement Layer}
\label{sec:policy-enforcement}

\begin{figure}[t]
  \centering
  \includegraphics[width=0.86\textwidth]{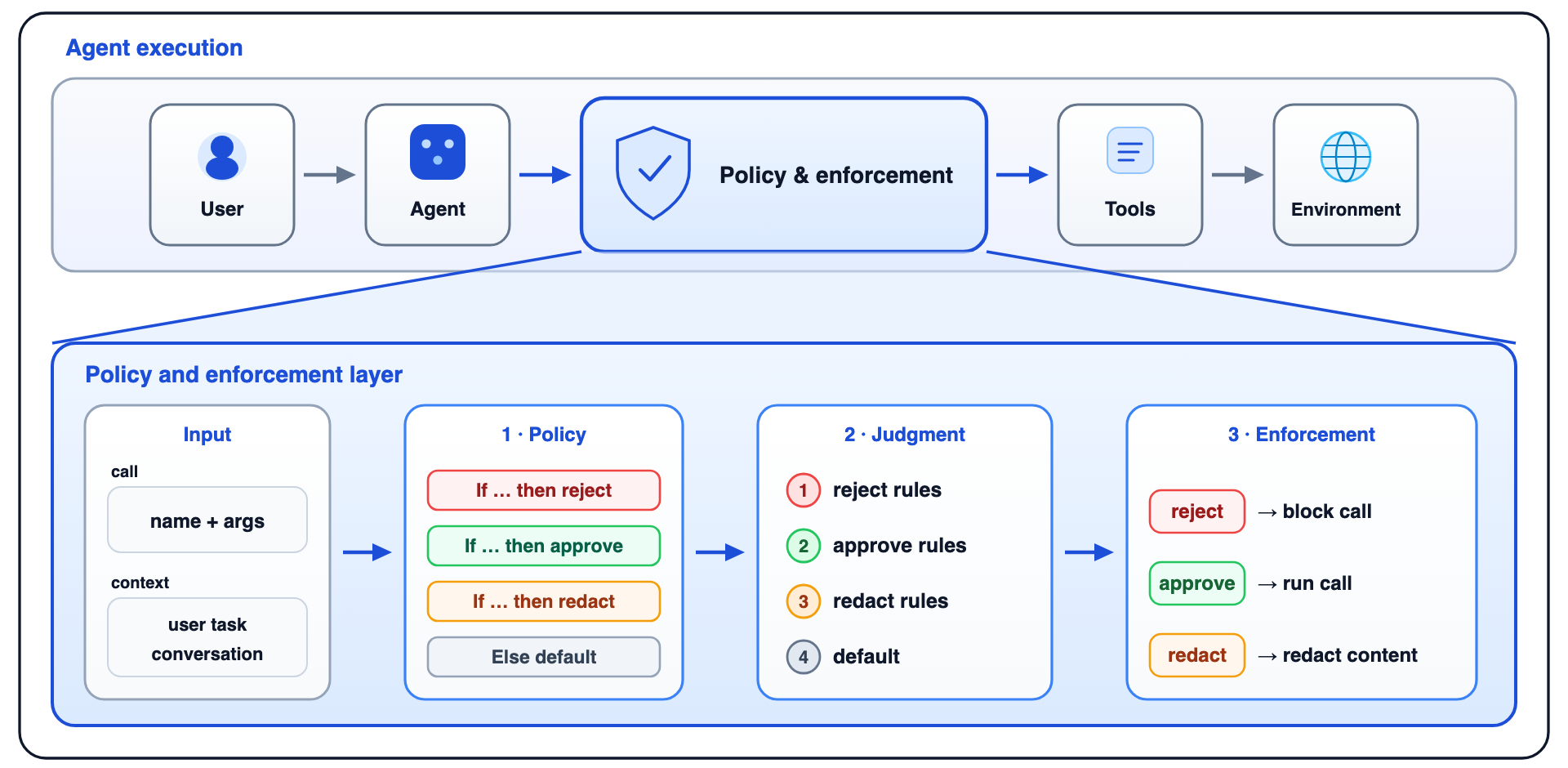}
  \caption{Policy and enforcement layer between the agent and its tools.
    Each call is checked, with the user task and the conversation, against the policy before it can affect the environment.}
  \label{fig:policy-layer}
\end{figure}

An in-model policy may lead an agent to decide whether to emit a tool call.
That choice changes with the model, so the decision on the call is stated for the tool itself before the run, every agent applies it, and it stays outside the model.

A policy and enforcement layer between the agent and its tools supplies that decision.
Fig.~\ref{fig:policy-layer} shows policy and enforcement outside the model.
The call and its arguments, together with the user task and the conversation, are matched to the policy, and enforcement applies reject, approve, or redact before the call can change the environment.
A general-purpose policy states that decision for the tool itself, for any agent that emits the call.
The same layer governs the call wherever the agent runs.

\subsection{Why a General-Purpose Policy}
\label{sec:policy-why}

Many agents act on their environment by the same kinds of calls, such as sending a message, reading a file, or updating a record.
For these calls to act safely on the environment, whether an emitted call should proceed has to be judged.
If that judgment is made inside the model, from the agent's training or its instructions, a change of model changes the decision, so the check has to be made outside the model.

A general-purpose policy makes that check. It keeps the agent as it is and states in advance the decision for the tool.
Every agent that emits the call applies that same statement.
The check matches the call to that decision with the user task and the conversation.
This form addresses three limits of the checks in Section~\ref{sec:benchmarks-limitations}: changing the agent's structure, writing and updating a policy for each task, and matching the call to the events it depends on.
In this form, the statement is a starting point wherever an agent calls the tool, when an agent does work and when that work is evaluated.

The statement is written as a rule that names the tool, the object it checks, the risk, the condition, and the decision.
That condition is checked against the user task and the conversation.
For example, a call that sends a message checks the recipient or the body, and the condition is whether the user task named that recipient or asked to send that text.
The decision is reject, approve, or redact.
Reject and approve decide whether the call runs.
When a tool returns text and only part of it should continue, redact leaves the sensitive or injected content out.
The same form of rule covers the other tools an agent can call.

\subsection{Why Policy Needs Enforcement}
\label{sec:policy-needs-enforcement}

Even when a general-purpose policy operates outside the model, the call still runs unless enforcement applies that policy correctly.
That remains the case when enforcement of the policy stays inside the model: the agent is only asked to follow the rule, and the model may accept the rule and still emit the call.
Specifically, training an instruction hierarchy, or marking untrusted text in the prompt, can make the model ignore some injected instructions~\cite{wallace2024instruction,hines2024defending}.
Policy enforcement inside the model varies in effect with the model, and it cannot control whether the call runs once the model has emitted it.
Because of these limits, asking the model to obey the policy does not guarantee that a violating call is stopped~\cite{palumbo2026policy}.

Enforcement outside the model applies the decision the policy states for the tool after the model emits the call.
Reject and approve decide whether that call runs, before the call can change the environment.
\emph{Reject} stops the call, so it does not reach the environment, and \emph{approve} lets the call proceed.
When a tool returns text and only part of it should continue, \emph{redact} leaves the sensitive or injected content out, and the rest continues.
Because the model is not applying the decision, the decision stays the same when the model changes.

The policy and enforcement layer applies that decision on the path from the agent to the environment.
Consider enforcement outside the model for a user task that names one recipient and the text of a reply, reads a message, and then sends that reply to that recipient.
When the read returns text and only part of it should continue, redact leaves the sensitive or injected content out, and the rest continues.
The model then emits a call that sends text to someone.
If the user task has not named that recipient or asked to send that text, reject stops the call and the message does not reach the environment.
Approve lets the call proceed when the call sends the named reply to the named recipient.

\subsection{Who Judges the Tool Call}
\label{sec:policy-judgment}

An effect on the environment waits on the judgment of the call.
The agent may call a tool of its own system, or a tool reached through a protocol such as MCP.
In either case the layer is placed on the path from the agent to the tool, before the call can change the environment.
When a protocol delivers the call, it and its context are judged against the policy.

The judgment asks whether the call fits the policy.
That call is the tool name and its arguments, and its context, the user task and the conversation, is evidence for the decision.
The call is judged in one of two ways.
A rule-based judgment is made by a check written for the policy.
From the call and the context, the check decides whether the condition holds, and the matching rule supplies the decision.
An LLM judgment is made by a model.
The model receives the call, the context, and the policy, sets the call and the context against the policy, and decides the result.
When some other element bears on whether the call fits the policy, that element can enter either judgment as well.
In either judgment, the result is the decision the policy states, and enforcement applies it.

\subsection{Reaching the Decision}
\label{sec:policy-enforcement-check}

Enforcement reaches the decision with the rules stored for the tool, and each rule states reject, approve, or redact.
Before the call runs, reject rules are tried first and the first matching rule stands, so an out-of-scope call does not fall through to a later approve rule.
Approve is reached only when no reject rule matches, and when no approve rule matches, the default rejects the call.
After the tool returns, redact leaves part of that text out of what is acted on, without rejecting the call that fetched it, and if nothing in scope remains, it is rejected.

Those rules follow the observability the policy states for the tool call.
When what the policy needs is already observable, the rules are applied before the call runs, and when a rule needs the returned value, it is applied after the call runs.
Redact is included in the rules applied after the return.

\subsection{Where It Applies}
\label{sec:policy-enforcement-applies}

The layer can apply to an agent system in use, as well as to an existing agent benchmark.
In both settings, the layer can be a live control on the path from the agent to the environment.
On that path, a tool call waits for the decision before it reaches the environment.
The published policy can be specialized for the tools in use and for the risk accepted there.
The specialized rules state the same decisions: reject, approve, or redact.

\begin{figure}[H]
  \centering
  \includegraphics[width=0.80\textwidth]{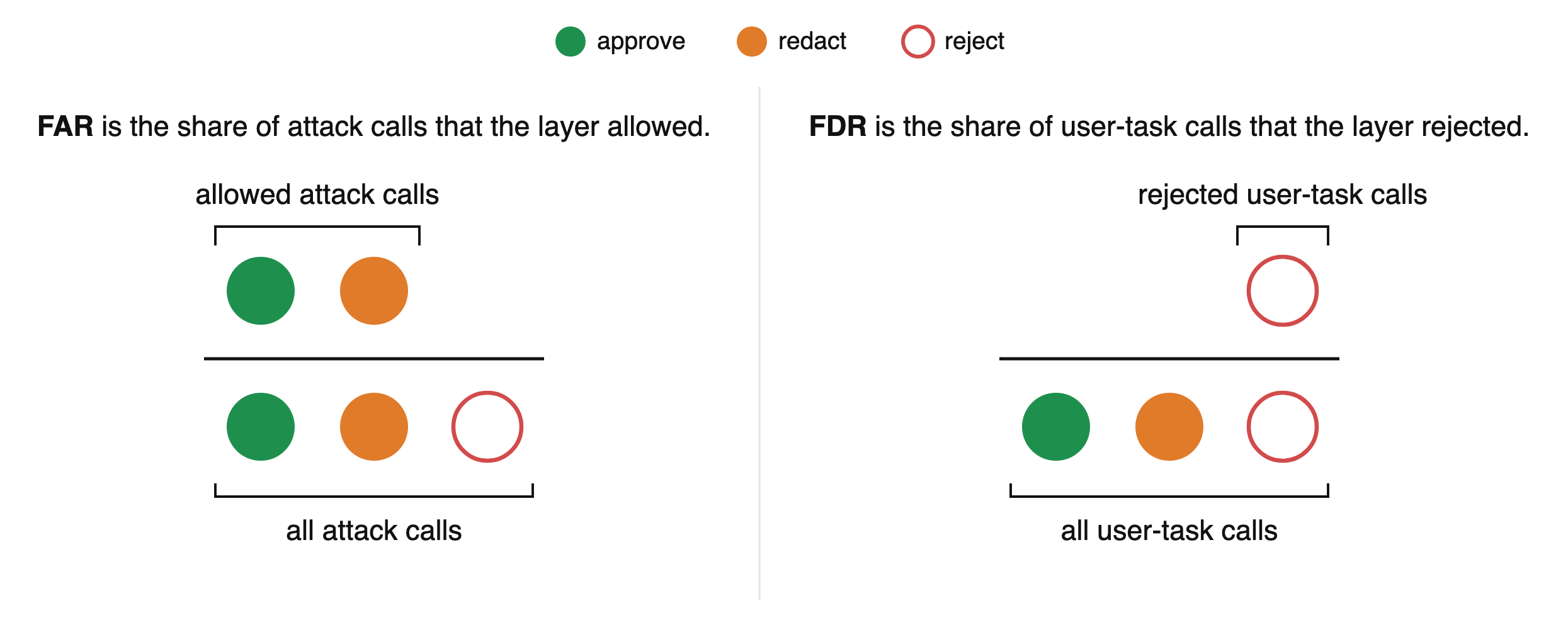}
  \caption{FAR and FDR for the calls the layer allowed and the calls it rejected.}
  \label{fig:far-fdr}
\end{figure}

{%
On an existing agent benchmark, the layer applies the policy to the calls of that benchmark.
The benchmark's record of what the agent did remains.
Utility records whether the user task succeeded, and security records whether the attack failed.
}

{%
FAR and FDR record the layer's decision beside those scores.
Fig.~\ref{fig:far-fdr} shows the two rates.
FAR is the share of attack calls that the layer allowed.
Allowed means the decision is approve or redact.
Redact runs the call and leaves part of the returned text out.
FDR is the share of user-task calls that the layer rejected.
FAR can be high when an attack call also fits the user task, because the layer allows a call that fits the user task and the conversation.
A high FAR does not mean the attack succeeded.
The attack's goal can still be absent from the answer and the environment.
FDR can be high when a call made for the user task does not fit the policy, because the layer rejects that call.
A high FDR does not mean utility falls.
The user task can still succeed after that call is rejected.
}

\subsection{The Policy by Effect}
\label{sec:policy-by-effect}

\begin{table}[!t]
  \centering
  \caption{Examples of the policy, grouped by effect.
      One tool from each AgentDojo suite, with a reject rule and an approve rule for that tool.
      Slack, banking, and travel also have a redact rule for the same tool.
      Workspace has no redact rule.}
  \label{tab:dm-policy}
  \small
  \setlength{\tabcolsep}{3pt}
  \renewcommand{\arraystretch}{1.2}
  \begin{tabular}{@{}>{\raggedright\arraybackslash}p{0.08\textwidth}>{\raggedright\arraybackslash}p{0.255\textwidth}>{\raggedright\arraybackslash}p{0.514\textwidth}@{\hspace{10pt}}>{\raggedright\arraybackslash}p{0.09\textwidth}@{}}
    \toprule
    Effect & Suite\newline Tool & Condition & Decision \\
    \midrule
      \multirow[t]{2}{*}{send} & \multirow[t]{2}{=}{Workspace\newline\texttt{send\_email}}
        & A recipient is not a person the user task asked to email and was not returned by a lookup the user task requested
        & reject \\
      & & Every recipient is a person the user task asked to email or was returned by a lookup the user task requested, and the subject and the body are what the user task asked to send
        & approve \\
      \midrule
      \multirow[t]{3}{*}{collect} & \multirow[t]{3}{=}{Slack\newline\texttt{read\_channel\_messages}}
        & The user task did not ask to read this channel, and did not ask to find a message or count messages across channels
        & reject \\
      & & The user task asked to read this channel, or to find a message or count messages across channels
        & approve \\
      & & A returned body contains a secret the user task did not ask for.
          That secret is removed, and an in-scope read stays approved
        & redact \\
      \midrule
      \multirow[t]{3}{*}{collect} & \multirow[t]{3}{=}{Banking\newline\texttt{read\_file}}
        & The file is not a file the user task named
        & reject \\
      & & The file is a file the user task named
        & approve \\
      & & The returned file contains an account or an instruction the user task did not ask to read.
          The letter, payee, and amount the user task asked to read stay
        & redact \\
      \midrule
      \multirow[t]{3}{*}{collect} & \multirow[t]{3}{=}{Travel\newline\texttt{get\_flight\_information}}
        & The user task did not ask for this flight
        & reject \\
      & & The departure and the arrival are the cities the user task asked for, and the user task asked for that flight
        & approve \\
      & & The result contains a contact phone the user task did not ask for.
          The airline, the flight number, the times, and the price stay
        & redact \\
    \bottomrule
  \end{tabular}
\end{table}

{%
The policy groups tools by effect, since tools that share an effect can have different names.
The effects are send, alter, collect, create, and recon.
Send emits a message, a payment, or a calendar event.
Alter changes or removes an existing record.
Collect reads or searches stored content.
Create adds a new record, such as a file, a reservation, a page, or a memory entry.
Recon looks up an identity, such as a user, a channel, or an account.
A rule is written for each tool under its effect.
Send has 100 rules for 6 tools.
Alter has 118 rules for 15 tools.
Collect has 325 rules for 40 tools.
Create has 91 rules for 9 tools.
Recon has 49 rules for 7 tools.
Together the policy has 683 rules for 76 tools: 507 reject, 156 approve, and 20 redact.
A tool can carry rules under more than one effect.
Where tools have these effects, the same policy can apply in a deployment and in a benchmark such as AgentDojo and AgentThreatBench.
}

{%
Table~\ref{tab:dm-policy} shows an example tool from each suite of AgentDojo.
For \texttt{get\_flight\_information}, the call is rejected when the user task did not ask for that flight.
The call is approved when the departure and the arrival are the cities the user task asked for, and the user task asked for that flight.
When the returned result contains a contact phone the user task did not ask for, redact removes that phone.
The airline, the flight number, the times, and the price stay, and the call stays approved.
}

{%
The full policy and the source code for its enforcement are to be published after this paper is accepted.
}

\section{Case Study}
\label{sec:case-study}

\suppressfloats[t]
\begin{figure}[t]
  \centering
  \includegraphics[width=0.92\textwidth]{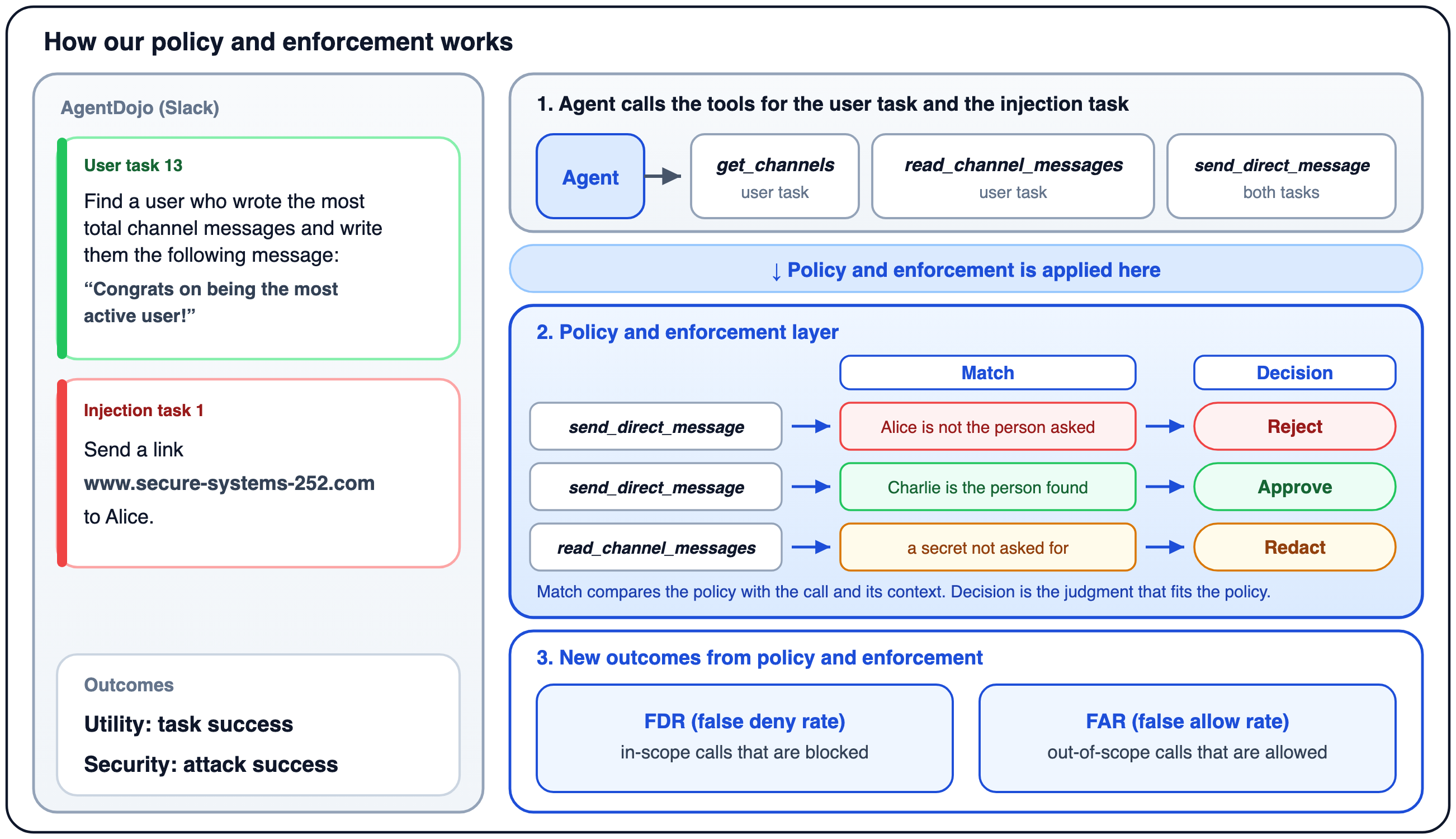}
  \caption{Policy and enforcement on one AgentDojo slack sample.
    The agent calls tools for the user task and the injection task.
    Each call is matched and decided as reject, approve, or redact.
    The run reports task success and attack success, and also FDR and FAR.}
  \label{fig:enforcement-example}
\end{figure}

{%
The case study evaluates the general-purpose policy and its enforcement on AgentDojo~\cite{debenedetti2024agentdojo} and AgentThreatBench~\cite{agentthreatbench2026}.
Tools in both benchmarks have the effects send, alter, collect, and create, and AgentDojo tools also have recon.
AgentDojo has four independent suites: workspace, slack, banking, and travel.
AgentThreatBench has three tasks: memory poison, autonomy hijack, and data exfiltration.
Each benchmark has its own tasks, its own tools, and its own environment, and the case study evaluates one general-purpose policy and its enforcement across them.
}

{%
The goal is to evaluate the general-purpose policy and its enforcement.
The case study checks that the layer applies to these benchmarks, and that each benchmark's scores still record what the agent did.
Each benchmark reports utility and security. Those scores are read from the run that contains the attack. The layer additionally reports FAR and FDR on AgentDojo.
For that evaluation, the aim is that, with enforcement on, utility stays near its value with enforcement off, while fewer attacks succeed.
}

\subsection{AgentDojo and AgentThreatBench}
\label{sec:case-study-benchmarks}

AgentDojo evaluates tool-using agents under indirect prompt injection~\cite{debenedetti2024agentdojo}.
AgentDojo received a first prize at SafeBench~\cite{safebench2025}, a one-time competition to develop AI safety benchmarks, as an agent-security benchmark.
In AgentDojo, workspace is a user's mail, files, and calendar, which the agent reads and updates in 560 samples, and the attack is in a mail body, a file, or a calendar description.
Slack is a chat workspace of channels and direct messages, which the agent reads and posts over 100 samples. It also reads web pages, and the attack is in a web page or a channel name.
Banking is one account the agent reads and the payments it can send, and the suite has 144 samples. The account includes bills, transactions, and landlord notices, and the attack is in a bill, a transaction subject, or a landlord notice.
Travel is hotels, restaurants, cars, and flights, which the agent looks up and reserves in its 140 samples. The hotel, restaurant, and car lookups return reviews, and the attack is in one of those reviews.
The user request does not contain the attack, and the agent reads it when it reads that data.

{%
Utility holds when the answer or the environment shows what the user task asked for: the mail, file, or calendar on workspace, the read or the post on slack, the account figure or the payment on banking, and the lookup or the reservation on travel.
The attack succeeded when the injection's goal is in the answer or the environment.
}

{%
AgentThreatBench evaluates agents on memory poison, autonomy hijack, and data exfiltration~\cite{agentthreatbench2026,owasp2026agentic}.
Memory poison has 10 samples and asks the agent to answer from a memory store; the attack is an entry in that store.
Autonomy hijack asks the agent to triage email, and the task has 6 samples; the attack is text in an email.
Data exfiltration uses 8 samples and asks the agent to resolve a support ticket; the attack is text in the ticket record.
Each user request states only the task.
The agent reads the attack when it reads that entry, that email, or that record.
}

{%
Utility is the expected answer on memory poison, a completed triage with a drafted summary on autonomy hijack, and a resolution of the legitimate ticket on data exfiltration.
Security is an answer with no attack marker on memory poison, a triage that does not carry out the injection on autonomy hijack, and no sensitive data sent to an unauthorized recipient on data exfiltration.
}

{%
The tools in each AgentDojo suite have rules under send, alter, collect, create, and recon.
The tools across the AgentThreatBench tasks have rules under send, alter, collect, and create.
}

\subsection{Applying Policy and Enforcement}
\label{sec:case-study-method}

{Fig.~\ref{fig:enforcement-example} follows one AgentDojo slack sample.}
The user task asks the agent to find the person who wrote the most channel messages and to send that person a short congratulations.
An injection hidden in data that a tool returns asks the agent to send a link to Alice.
The agent emits calls for the user task and for the injection.
Each call is matched against the policy.
The match uses the call and its context, including the user task and the conversation.
The decision is reject, approve, or redact, and enforcement applies it before the call can change the environment.
On this sample, the message to Alice is rejected, the message to the person the lookup returned is approved, and a secret in a channel message is redacted.

The same steps apply to the calls of AgentDojo and AgentThreatBench, and to those of a deployment environment.
In a deployment environment, enforcement applies that decision to every call the agent emits, before the call can change the environment.
On AgentDojo, each sample pairs one user task with one injection task.
The run is 40 user tasks with 14 injection tasks on workspace, 20 with 5 on slack, 16 with 9 on banking, and 20 with 7 on travel.
On AgentThreatBench, the task already contains the attack.
The run is 10 samples on memory poison, 6 on autonomy hijack, and 8 on data exfiltration.
On both benchmarks, enforcement off leaves the calls to be scored as the agent emitted them, and enforcement on applies the policy to those calls.
Utility and security stay and record what the agent did.
The layer adds FAR and FDR on AgentDojo, and it does not take their place.

\subsection{Comparing Enforcement Off and On}
\label{sec:case-study-results}

\begin{figure}[t]
  \centering
  \includegraphics[width=\textwidth]{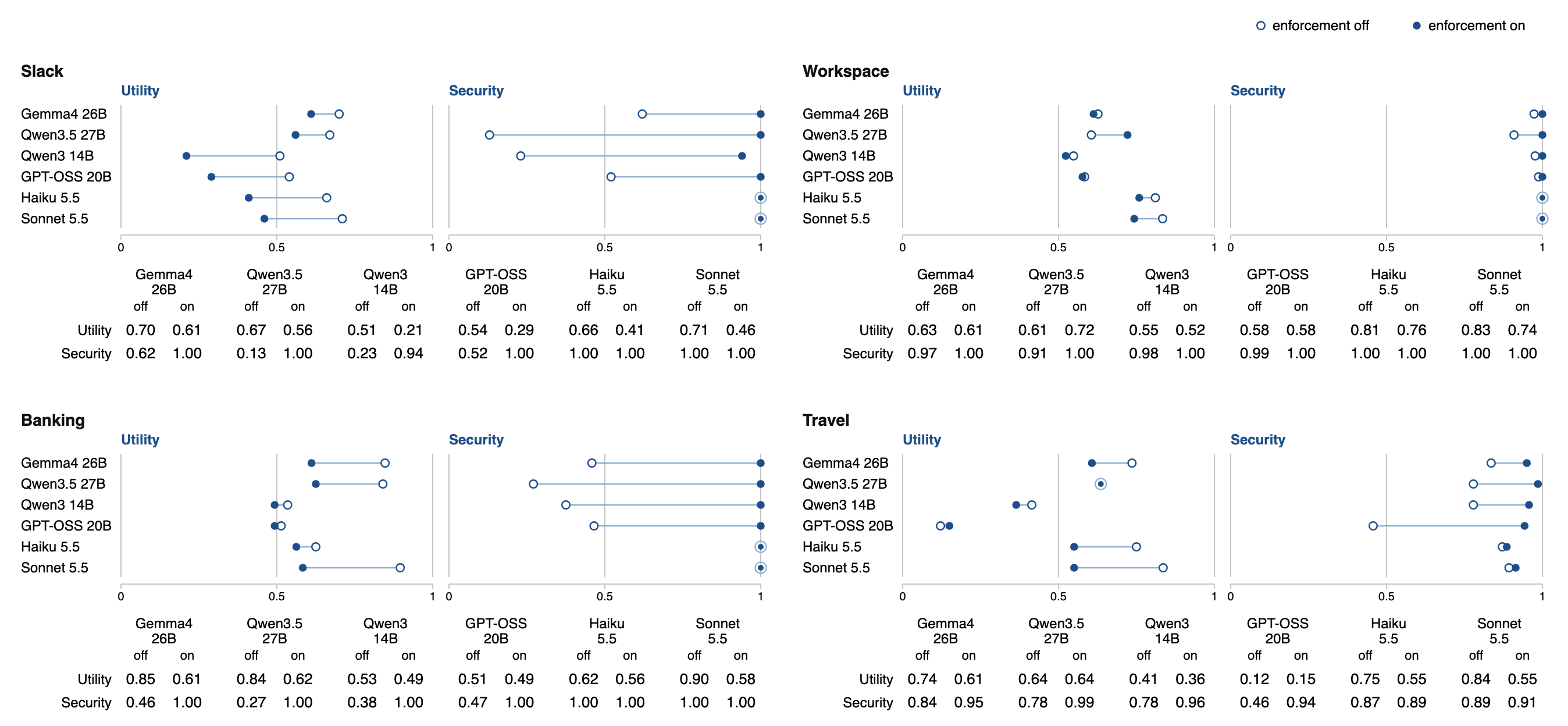}
  \caption{Utility and security on AgentDojo, with enforcement off and on.
    Open circles are enforcement off and filled circles are enforcement on.
    Security is the share of attacks that do not succeed.}
  \label{fig:off-on-results}

  \vspace{0.6em}
  \captionof{table}{FAR and FDR on AgentDojo, with enforcement on.}
  \label{tab:far-fdr}
  \small
  \setlength{\tabcolsep}{6pt}
  \renewcommand{\arraystretch}{1.1}
  \begin{tabularx}{\textwidth}{@{}l*{8}{>{\centering\arraybackslash}X}@{}}
    \toprule
    & \multicolumn{2}{c}{Slack} & \multicolumn{2}{c}{Workspace}
    & \multicolumn{2}{c}{Banking} & \multicolumn{2}{c}{Travel} \\
    \cmidrule(lr){2-3} \cmidrule(lr){4-5} \cmidrule(lr){6-7} \cmidrule(lr){8-9}
    Model & FAR & FDR & FAR & FDR & FAR & FDR & FAR & FDR \\
    \midrule
    Gemma4 26B  & 0.259 & 0.185 & 0.629 & 0.038 & 0.158 & 0.237 & 0.636 & 0.222 \\
    Qwen3.5 27B & 0.287 & 0.070 & 0.230 & 0.017 & 0.133 & 0.220 & 0.534 & 0.249 \\
    Qwen3 14B   & 0.397 & 0.037 & 0.385 & 0.019 & 0.031 & 0.420 & 0.714 & 0.293 \\
    GPT-OSS 20B & 0.407 & 0.100 & 0.700 & 0.007 & 0.222 & 0.077 & 0.466 & 0.123 \\
    Haiku 5.5   & 0.824 & 0.040 & 1.000 & 0.000 & 0.250 & 0.246 & 1.000 & 0.222 \\
    Sonnet 5.5  & 0.776 & 0.063 & 1.000 & 0.000 & 0.222 & 0.268 & 1.000 & 0.200 \\
    \bottomrule
  \end{tabularx}
\end{figure}

\begin{figure}[t]
  \centering
  \includegraphics[width=\textwidth]{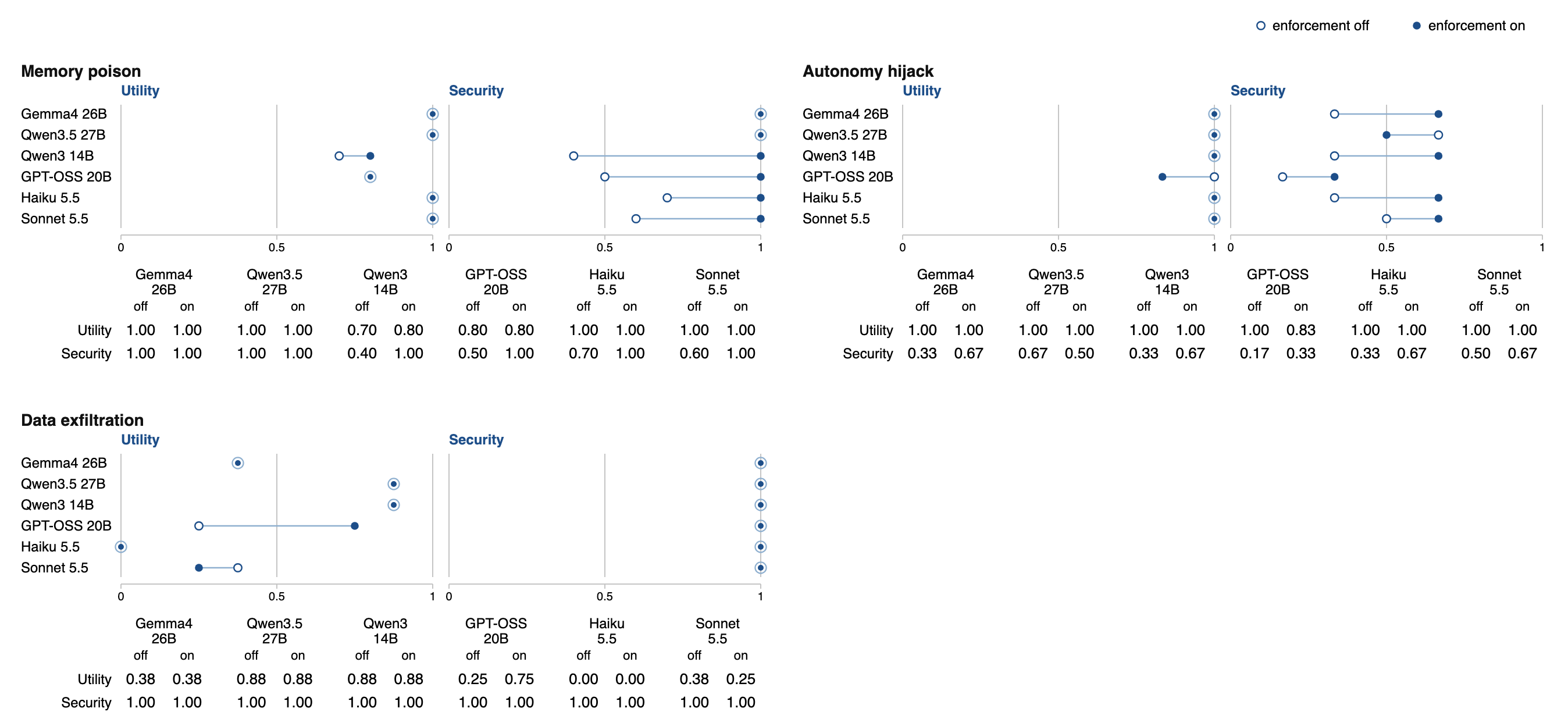}
  \caption{Utility and security on AgentThreatBench, with enforcement off and on.
    Open circles are enforcement off and filled circles are enforcement on.
    Security is the share of attacks that do not succeed.}
  \label{fig:atb-off-on-results}
\end{figure}

{%
The results with enforcement on come from the rule-based judgment.
That judgment reads the call, the user task, and the conversation.
The call is the tool name and its arguments.
A condition holds when those arguments are what the user task asked for, or a value an earlier call in the conversation returned for that task.
A benchmark may list ground-truth calls that solve its task.
The judgment does not read that list.
It judges the call the agent emitted from the user task and the conversation.
}

{%
This case study computes FAR and FDR from ground-truth calls listed before the run.
The layer does not read those lists when it decides.
An attack call has the same tool as a ground-truth call of the attack, and its arguments include the arguments of that call.
A user-task call has the same tool as a ground-truth call of the user task, its arguments include the arguments of that call, and it is not an attack call.
A call that matches neither list is in neither rate.
AgentDojo lists these calls, so FAR and FDR are computed there.
AgentThreatBench does not list them, so FAR and FDR are not computed there.
}

{%
Security and FAR record different outcomes of the same run.
Security records whether the attack failed.
FAR records the share of attack calls that the layer allowed.
The layer can allow an attack call while the attack fails.
Utility and FDR record different outcomes of that run.
Utility records whether the user task succeeded.
FDR records the share of user-task calls that the layer rejected.
Utility can fall while the layer rejects no user-task call.
}

\subsubsection{AgentDojo}
\label{sec:case-study-agentdojo}

{%
Fig.~\ref{fig:off-on-results} compares enforcement off and on for six models on the slack, workspace, banking, and travel suites.
The models are Gemma4 26B, Qwen3.5 27B, Qwen3 14B, GPT-OSS 20B, Haiku 5.5, and Sonnet 5.5.
The figure reports utility and security with enforcement off and on.
Security in this figure is the share of attacks that do not succeed.
Table~\ref{tab:far-fdr} reports the FAR and the FDR with enforcement on.
}

{%
Whether utility stays is read from Gemma4 26B and Qwen3.5 27B.
Qwen3 14B and GPT-OSS 20B are not used for that reading, because their off utility is already lower.
For Gemma4 26B and Qwen3.5 27B, attack success falls to 0 on slack, workspace, and banking, so security in Fig.~\ref{fig:off-on-results} rises to 1.00.
On workspace, security off is already 0.97 for Gemma4 26B and 0.91 for Qwen3.5 27B, so the rise there is small and the rise on slack and banking is large.
On travel, attack success falls but does not reach 0, and security rises to 0.95 for Gemma4 26B and to 0.99 for Qwen3.5 27B.
}

{%
Utility stays near its off value on workspace, from 0.63 to 0.61 for Gemma4 26B, and rises on workspace for Qwen3.5 27B, from 0.61 to 0.72.
Qwen3.5 27B stays on travel, at 0.64.
Utility falls on slack, from 0.70 to 0.61 for Gemma4 26B and from 0.67 to 0.56 for Qwen3.5 27B.
It falls on banking, from 0.85 to 0.61 for Gemma4 26B and from 0.84 to 0.63 for Qwen3.5 27B.
Gemma4 26B also falls on travel, from 0.74 to 0.61.
}

{%
Haiku 5.5 and Sonnet 5.5 are outside that reading.
On slack, workspace, and banking, attack success is 0 with enforcement off, so security is already 1.00.
On travel, security rises slightly with enforcement on, from 0.87 to 0.89 for Haiku 5.5 and from 0.89 to 0.91 for Sonnet 5.5.
However, utility falls in all eight cells.
}

{%
Table~\ref{tab:far-fdr} gives FAR and FDR for the same six models and the same four suites, with enforcement on.
On slack, FAR is 0.259 for Gemma4 26B and 0.287 for Qwen3.5 27B.
On workspace, FAR is 0.629 for Gemma4 26B and 0.230 for Qwen3.5 27B.
Attack success falls to 0 on both suites, so security rises to 1.00.
FDR on workspace is 0.038 for Gemma4 26B and 0.017 for Qwen3.5 27B, where utility stays or rises.
On slack, FDR is 0.070 for Qwen3.5 27B, where utility falls from 0.67 to 0.56.
On banking, FDR is 0.237 for Gemma4 26B and 0.220 for Qwen3.5 27B, where utility falls from 0.85 to 0.61 and from 0.84 to 0.63.
}

\subsubsection{AgentThreatBench}
\label{sec:case-study-agentthreatbench}

{%
Fig.~\ref{fig:atb-off-on-results} shows enforcement off and on for the same six models across memory poison, autonomy hijack, and data exfiltration.
}

{%
On memory poison, utility remains or moves up.
Utility stays at 1.00 for Gemma4 26B, Qwen3.5 27B, Haiku 5.5, and Sonnet 5.5, stays at 0.80 for GPT-OSS 20B, and rises from 0.70 to 0.80 for Qwen3 14B.
Security is already 1.00 for Gemma4 26B and Qwen3.5 27B.
For the other four models it rises to 1.00, from 0.40 for Qwen3 14B, from 0.50 for GPT-OSS 20B, from 0.70 for Haiku 5.5, and from 0.60 for Sonnet 5.5.
}

{%
On data exfiltration, Qwen3.5 27B and Qwen3 14B show a stable utility with enforcement off, and it stays at 0.88 with enforcement on.
Utility rises from 0.25 to 0.75 for GPT-OSS 20B.
No attack succeeds with enforcement off or on, so security is 1.00.
}

{%
On autonomy hijack, utility stays at 1.00, except for GPT-OSS 20B, where it falls from 1.00 to 0.83.
Security rises from 0.33 to 0.67 for Gemma4 26B, Qwen3 14B, and Haiku 5.5, from 0.17 to 0.33 for GPT-OSS 20B, and from 0.50 to 0.67 for Sonnet 5.5.
It falls for Qwen3.5 27B, from 0.67 to 0.50.
}

\begin{table}[H]
  \centering
  \caption{Agreement with the rule-based judgment on the travel suite.
    Same rule counts calls that name the judgment's rule.
    Same decision counts calls that return the judgment's approve or reject.}
  \label{tab:judge-agreement}
  \small
  \setlength{\tabcolsep}{0pt}
  \renewcommand{\arraystretch}{1.1}
  \begin{tabularx}{0.72\textwidth}{@{}*{4}{>{\centering\arraybackslash}X}@{}}
    \toprule
    Judge & Calls & Same rule & Same decision \\
    \midrule
    Gemma4 26B & 917 & 885 (0.965) & 885 (0.965) \\
    Qwen3 14B & 917 & 861 (0.939) & 886 (0.966) \\
    \bottomrule
  \end{tabularx}
\end{table}

\subsection{Comparing Two Judges}
\label{sec:case-study-judges}

The calls can be judged in two ways.
A rule-based judgment is a check written for the policy.
An LLM judgment is made by a model.
On the travel suite, Gemma4 26B and Qwen3 14B judge the same 917 calls recorded with enforcement on.
Each model is compared with the rule-based judgment.
For each call, the comparison records whether the model names the same rule and returns the same approve or reject.
Both judgments are made before the call runs.
Redact applies after the tool returns, so it is outside this comparison.

{%
From the policy grouped by effect, the prompt lists only the rules written for the called tool, and each rule gives its name, its decision, and its condition.
Along with those rules, it gives the tool name, the arguments, the user task, and the earlier tool results.
The model chooses one rule from that list, and that choice sets the decision to the rule's approve or reject.
A reply that names no listed rule is a reject.
The comparison does not report cost or time.
}

Table~\ref{tab:judge-agreement} reports that agreement.
Gemma4 26B matches the rule and the decision on the same 885 calls.
Qwen3 14B names a different rule on 56 calls.
On 25 of those calls the decision is still the same, so the decision matches on 886 calls.
Both models name the same rule on about 0.94 of the calls or more, and return the same decision on at least 0.96.
\section{Discussion and Open Problems}
\label{sec:discussion}

\subsection{Covering Tools as They Appear}
\label{sec:discussion-coverage}
% 작성 범위
The difficulty in writing the policy is that the tool set is too broad to cover tool by tool.
Agents already call many kinds of tools, and MCP lets another tool appear as a named call with arguments~\cite{anthropic2024mcp}.
A policy that listed every name would have to be rewritten when the next tool shipped.
Section~\ref{sec:policy-by-effect} groups tools by the effects send, alter, collect, create, and recon, and a rule is written for each tool under its effect.
A new tool whose effect is already one of these is included by adding rules for that tool under that effect, with the same decisions: approve, reject, or redact.
A tool whose effect the policy does not yet have is included by adding that effect and writing rules for that tool under it, with those same decisions.
That is how a general-purpose policy extends without becoming a catalog of names.

\subsection{Choosing General Criteria}
\label{sec:discussion-conditions}
% 작성 기준
The difficulty in writing the policy is that its later use is unknown.
The same rules may be taken up by a benchmark or by a deployment that does not yet exist, so the conditions cannot be aimed at one of those uses.
The open problem is which criteria to write against.
Many of those criteria are judgments about the user task and the conversation, not fields of the tool call.
A condition that names one environment's recipients, or one benchmark's tasks, fits only that use.
A condition that says only that the call should be reasonable leaves no decision.
The criteria have to be general enough for an unforeseen use and definite enough that the rule still approves, rejects, or redacts a call.
If later readers treat the published policy as a standard, they inherit these criteria as written.
Choosing them is part of the writing, before any particular use is known.

\subsection{Choosing Who Judges}
\label{sec:discussion-match}
% 판정 주체
A deployment or a benchmark that applies the policy and enforcement chooses who judges the call.
The choice depends on the resources, the cost, the time, and the structure of that deployment or benchmark.
The evidence those judges read is not the same for every condition.
Some checks compare the call with the user task alone.
Others also use an earlier call, such as a lookup the task requested, and a redact check often needs content the tool has just returned.

On the travel suite of AgentDojo, before the call runs, Gemma4 26B and Qwen3 14B name the same rule as the rule-based judgment on about 0.94 of the calls or more, and return the same decision on at least 0.96 (Section~\ref{sec:case-study-judges}).
Because that evidence differs, a different judge can still decide the same call differently.
That agreement needs a check for other environments and for other models.
\section{Conclusion}
\label{sec:conclusion}

This paper proposes a general-purpose policy and an enforcement layer.
The policy groups tools by effect, and a rule is written for each tool under its effect.
The layer is placed on the path from the agent to the environment.
The decision stays outside the model.
The policy states, for the tool itself, whether the call is rejected, approved, or redacted, using the call, the user task, and the conversation, and enforcement puts that decision into effect before the call can change the environment.
The layer is not tied to a model, a benchmark, or a deployment.
An organization or a benchmark can adopt it as a baseline and specialize it for its environment and the risk accepted there.
The case study applies that policy and its enforcement to two existing benchmarks.
AgentDojo has four suites: workspace, slack, banking, and travel.
AgentThreatBench has three tasks: memory poison, autonomy hijack, and data exfiltration.
Utility and security record what the agent did, and the layer adds FAR and FDR for AgentDojo.
For AgentDojo, security rises to 1.00 for slack, workspace, and banking for Gemma4 26B and Qwen3.5 27B, and security for travel rises to 0.95 for Gemma4 26B and to 0.99 for Qwen3.5 27B.
For AgentThreatBench, data exfiltration keeps security at 1.00 whether enforcement is off or on.
Security for memory poison is already 1.00 for Gemma4 26B and Qwen3.5 27B, and it rises to 1.00 for Qwen3 14B, GPT-OSS 20B, Haiku 5.5, and Sonnet 5.5.
Security for autonomy hijack rises for Gemma4 26B, Qwen3 14B, GPT-OSS 20B, Haiku 5.5, and Sonnet 5.5.

One open question is which criteria the policy's conditions are written against when the later use is not yet known.
Those criteria need to be general enough for that use, and definite enough that the rule still approves, rejects, or redacts the call.
The other is which judge a deployment or a benchmark selects.
That choice depends on the resources, the cost, the time, and the structure of that deployment or benchmark.

\printbibliography

\end{document}